*Report from the Workshop*

# Doing More for Less in Space

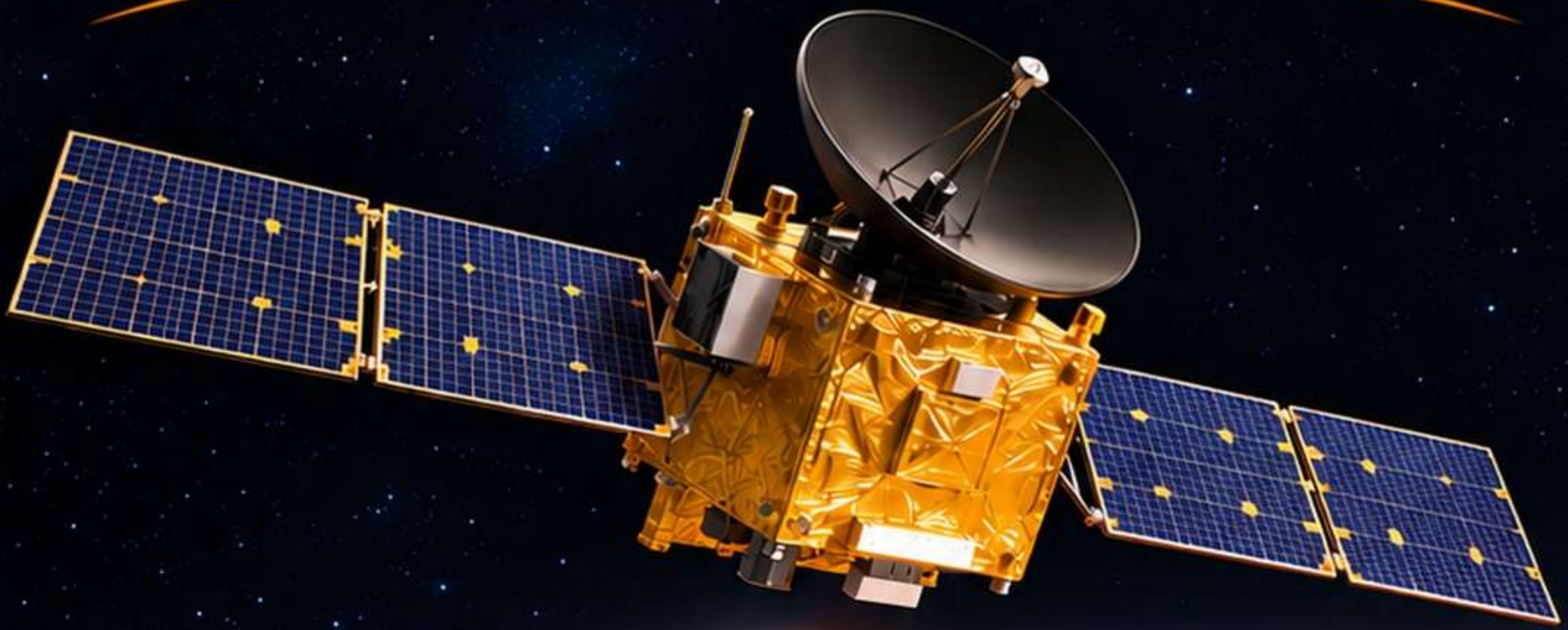

## Colorado Space Policy Center

**Daniel Baker,** *Director*
**Jack O. Burns,** *Associate Director*
**Michele Callagy,** *Chief of Staff*

Richard Obermann | Bill Possel | Kevin Strait | Carter Balow | Skyler McCabe

**13–14 October 2026** | **Boulder, CO**

# Workshop on *Doing More for Less in Space*

**October 13–14, 2026**

***Colorado Space Policy Center | University of Colorado Boulder***

## CONTENTS

# EXECUTIVE SUMMARY

The United States faces a fundamental challenge in space exploration: how to maximize scientific and operational returns in an environment of increasingly constrained resources. ***Doing more for less*** isn’t simply trying to reduce mission costs whenever possible. It also demands a critical examination of the institutional practices, technical requirements, and funding mechanisms that determine how effectively the nation’s space investments translate into scientific discoveries.

To address this challenge, the *Colorado Space Policy Center* convened a workshop at the University of Colorado Boulder’s Laboratory for Atmospheric and Space Physics, bringing together participants with distinguished backgrounds in government, academia, industry, and the space policy community. Discussions examined opportunities to improve space science mission development and execution while preserving technical rigor and scientific ambition.

***Principal Findings***. The workshop highlighted several interconnected challenges:

- **Risk management and mission assurance**: Inflexible application of legacy redundancy, testing, and oversight requirements can increase costs and schedules without necessarily improving mission outcomes. Risk should be evaluated in the context of specific scientific objectives and consequences of failure.
- **Procurement and institutional processes**: Prescriptive requirements, administrative burdens, and inconsistent acquisition practices can discourage innovation and divert resources from mission development.
- **Funding stability and mission opportunities**: Unpredictable funding and irregular flight opportunities undermine workforce continuity, technology development, and sustained scientific progress.

The workshop also identified several ways that mission effectiveness could be improved:

- **Cross-sector collaboration:** Greater sharing of best practices and capabilities among civil, commercial, academic, and national security space programs could expand technical capabilities and potentially enable additional flight opportunities, subject to the limitations of their differing authorities and requirements.
- **Scientific leadership:** Scientific objectives must remain central to scientific mission decisions, while communication with policymakers and the public should emphasize the discoveries that motivate space exploration and justify its risks.

***Proposed Policy Initiatives.*** Drawing on the workshop’s discussions, the report identifies three complementary levels of potential action:

- **Near-term administrative improvements**: Apply existing flexibilities in risk management, technical reviews, procurement, and mission assurance to the maximum extent practicable and appropriate. Reduce unnecessary administrative burdens while preserving accountability and engineering safeguards.
- **Agency-level reforms:** Improve acquisition and oversight practices, strengthen scientific participation in mission decisions, and develop more predictable mission opportunities and funding plans.

- **Longer-term policy changes:** Examine mechanisms for sustained program investment, expanded interagency and commercial partnerships when appropriate, and undertake coordinated improvements to infrastructure and institutional capabilities.

These potential initiatives are elaborated on in a series of recommendations found in the body of the report.

***Summary and Next Steps***. The proposed policy initiatives represent a synthesis of workshop discussions, not formally ranked or consensus recommendations. Their feasibility, benefits, costs, and risk implications require further evaluation. *The Colorado Space Policy Center* can help advance this process through independent policy analysis and engagement with NASA, Congress, industry, and the scientific community.

The central conclusion of the workshop is that doing more for less in space must mean maximizing scientific and mission value for a given level of resources—not simply conducting cheaper missions. Achieving that goal will require maintaining technical rigor while embracing institutional flexibility, predictable investment, and sustained scientific ambition.

# INTRODUCTION

Long before a spacecraft reaches the launch pad, choices that are made about risk, procurement, funding, and oversight shape what its mission can achieve. The Doing More for Less in Space workshop focused on those choices and the obstacles they can create in designing and implementing the most effective mission for a given level of resources. To be clear, the workshop title was not a call for a smaller space budget—achieving lower cost cannot be an end in itself. Rather, the challenge given to the workshop participants was how to maximize the scientific return for whatever level of resources was allocated to a mission.

The *Colorado Space Policy Center* (CSPC) convened the *Doing More for Less* workshop on October 13–14, 2026, at the University of Colorado Boulder’s Laboratory for Atmospheric and Space Physics (LASP). Participants brought distinguished backgrounds with extensive experience in government (both civil and national security space), academia, industry, science, engineering, and space policy to the workshop. As a result, the workshop deliberations were informed by lessons learned from both successful and unsuccessful missions, focusing primarily on robotic spaceflight while also considering lessons gained more broadly from civil, commercial, and national security programs.

Discussions were lively and competing views were encouraged. The workshop followed Chatham House (i.e., non-attribution) rules to allow for as open a discussion as possible. While the workshop did not try to arrive at a formal agreement on findings and recommendations, the two days of deliberations did lead to a general consensus in a number of areas, and those are called out in the workshop report. Those findings and recommendations should be considered informed opinions that will require further assessment of supporting evidence, existing policies and authorities, expected scientific benefits, life-cycle costs, accepted risks, and competing mission opportunities.

# WORKSHOP SUMMARY

The workshop agenda focused on seven areas that both individually and together have an impact on cost and mission effectiveness. The areas included: *risk management and tolerance, redundancy, oversight and insight, standards and processes, procurement, funding stability for small programs, and cadence of program opportunities.* While not having as direct an impact, the workshop participants also discussed collaboration across sectors as well as issues related to science communication.

The discussions in the *Doing More for Less in Space* workshop returned repeatedly to the same underlying problem: choices made with the intent of protecting mission success can also result in constraining the science that can be performed. Requirements established for the seven areas listed each serve purposes that participants recognized as important. The costs associated with each, however, can accumulate across a program. The question emerging from the discussions in the workshop was not simply whether to remove or modify requirements, but how to distinguish protections that materially improve outcomes from practices whose value is dependent on the specific mission and circumstances being considered. Bearing in mind the interdependencies associated with each of the workshop topics, the following subsections discuss the workshop deliberations for each of the agenda topics.

### *Risk Management and Tolerances*

The workshop participants agreed that a planetary probe, a replaceable small satellite, and a crewed spacecraft should not carry the same risk assurance burden [1]. Their failure consequences differ profoundly. Loss of human life cannot be traded against a lower price; a failed robotic experiment may be an acceptable risk if another flight is possible and the scientific payoff justifies the attempt. Yet space agencies and institutions will too often apply inherited requirements as though every mission faced the same stakes. While workshop participants differed on how far to move from traditional assurance practices, there was a consensus that simply following legacy risk management practices without examining whether they need to be adapted for the circumstances of particular missions can impose costs that do not result in commensurate benefits to the mission.

The discussions emphasized that risk is not eliminated by adding reviews. Late changes to assurance expectations can force redesign, consume reserves and create schedule pressure without a demonstrated gain in reliability. Conversely, cutting assurance simply because a mission is inexpensive is no substitute for engineering judgment. The productive question is which failures matter most, what evidence supports the design, and who is authorized to accept the remaining risk [2].

Participants felt that the acceptable risk level should be established early by science, engineering and program leadership. Technical, cost and schedule tolerances should be explicit, recorded and revisited when new evidence warrants change. This protects teams from arbitrary shifts while preserving the ability to respond to genuine problems. It can also make it easier to explain an unsuccessful mission to Congress and the public: a deliberate decision to accept a certain risk level based on defensible criteria is good program management—not a management failure. In addition, the importance of protecting testing when budgets tighten was emphasized. Software updates, subsystem interactions, contingency responses, safe-mode entry and recovery need realistic integrated testing. Flight-like hardware-and-software testbeds can expose faults that component tests miss [3]. Decisions about spares should likewise focus on replacement lead times and mission-critical failure modes rather than a blanket inventory requirement.

> **Finding.** Risk management decisions should be mission-specific, documented and stable unless deliberately reassessed. A recurring flight program can sometimes tolerate more individual spacecraft risk than a one-off mission, but only when another opportunity is credible and affordable. Testing the integrated spacecraft, including software interactions, contingency behavior, safe-mode entry, and recovery, is central to understanding reliability.

### *Redundancy*

The topic of redundancy generated a great deal of discussion among the participants, informed by their experiences with both successful and unsuccessful missions.

Workshop participants noted that redundancy can save a mission. It can also add mass, power, interfaces, software, switching logic and new failure paths. A blanket ban on single-point failures can obscure three considerations: the component’s role in the mission, its likelihood of failure, and the cost of adding redundancy. A simpler spacecraft that can be tested thoroughly may be preferable to a more complex design whose interactions cannot be adequately verified on the available schedule.

The 2020 Emirates Hope Mars Mission was discussed as a mission that provided a useful illustration of tailoring redundancy levels to meet specific mission needs. Its team chose selective redundancy after comparing the design and test implications of a more extensively duplicated spacecraft [4]. The mission account suggested that the alternative could have delayed readiness beyond the planned launch window. The larger lesson that workshop participants took from the discussion was the need to evaluate reliability together with integration and verification—not to presume that selective redundancy is always cheaper or safer.

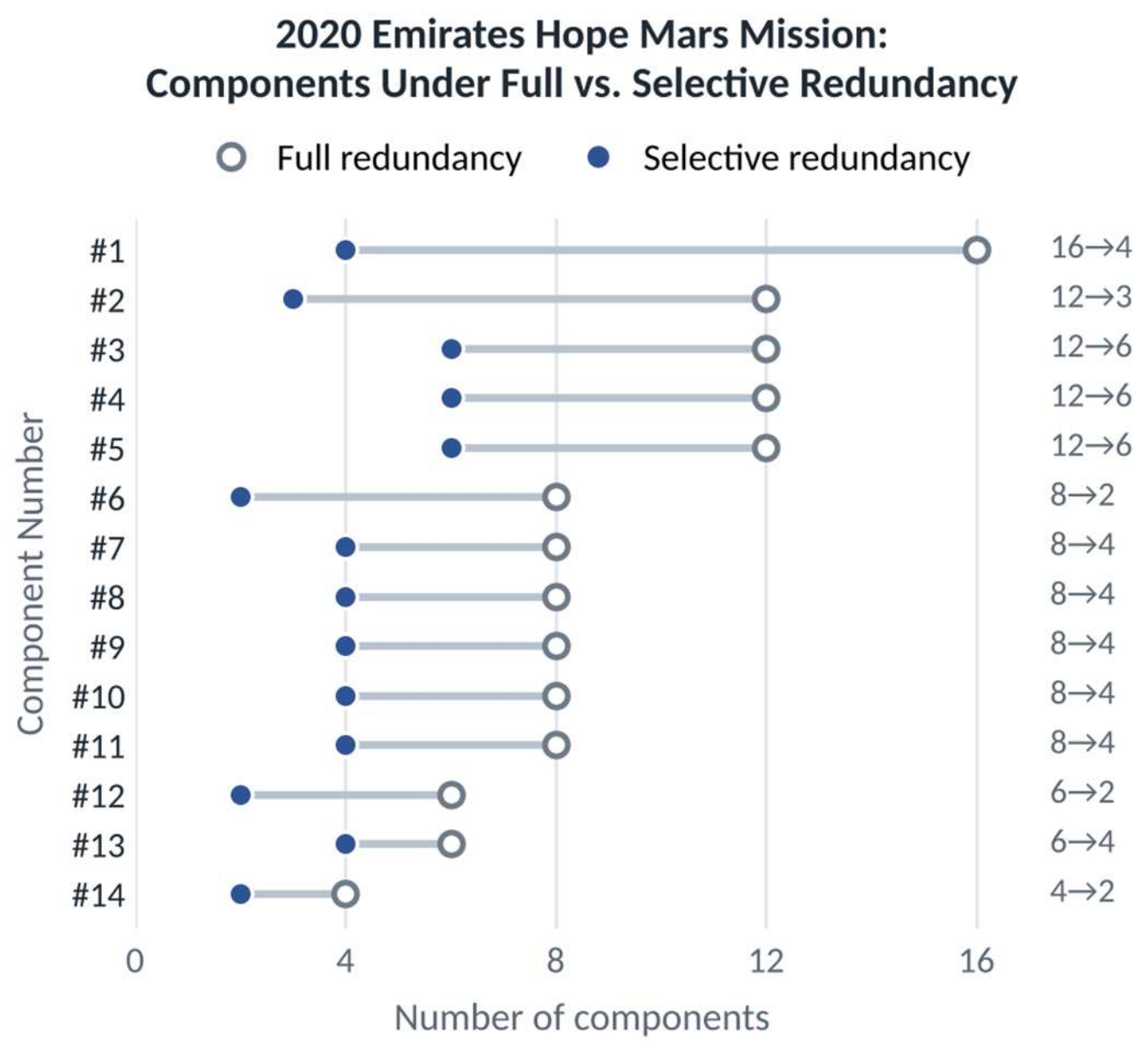

*Figure 1. Components under full vs. selective redundancy.*

**Finding.** Spacecraft architectures should be reviewed for their demonstrated failure consequences, common-mode vulnerabilities, and testability. Rigorous integrated verification needs to be preserved while allowing justified selective redundancy. Neither full nor selective redundancy was established as universally superior.

### *Oversight and Insight*

Workshop participants recognized that oversight and insight occupy different ends of a spectrum and are not mutually exclusive. Oversight is necessary where government must approve consequential decisions. Insight—access to engineering evidence and knowledge of how work is progressing—serves a different purpose. A sound program needs both, in proportions suited to the mission and the contractor’s demonstrated capability. Neither large review boards nor minimal government involvement is inherently the right answer.

There was much discussion at the workshop of the costs associated with the reviews associated with oversight. The cost of a review is not limited to the meeting. Engineers prepare extensive slide packages, repeat explanations for changing reviewers and respond to requests that may have little bearing on mission risk. When review effort crowds out design and testing, assurance can become self-defeating. A number of participants argued that small, qualified teams that examine drawings, analyses, software results and test records may identify consequential problems earlier and with less disruption.

There was also general agreement that continuity and independence matter. Experienced reviewers need sufficient access and authority, but they should also consider the cost and technical effects of their requests. Embedded technical representatives may help suitable projects resolve issues promptly; they require safeguards against unnecessary escalation and loss of independent judgment. Review effectiveness should ultimately be judged by risks found and resolved, not presentations delivered. In sum, workshop participants reached an overall consensus on the need to tailor the mix of oversight and insight to mission criticality and contractor capability, focusing the reviews on substantive technical evidence, experienced judgment, and measurable risk reduction.

> **Finding.** It is important to tailor the mix of oversight and insight to the criticality of the mission and to contractor capabilities. Oversight and insight serve different functions and need not be mutually exclusive. Projects benefit when reviews are based on substantive technical evidence, experienced judgment, and measurable risk reduction. Risk management, redundancy, and oversight cannot be addressed independently.

### *Standards and Processes*

The workshop discussion noted that standards are valuable because, in essence, they capture lessons paid for by earlier programs. However, standards become costly when applied without asking whether the assumptions behind the standards still hold. Requirements for reserves, technical margins, extended operations, and planetary protection deserve careful mission-by-mission justification and tailoring when appropriate. However, tailoring is not permission to discard safeguards: participants argued that changes to planetary protection, for example, require credible scientific rationale and appropriate consultation [5].

Technical margins and financial reserves solve different problems. A fixed mass margin may discourage a useful instrument even when the design has ample margin elsewhere; inadequate financial reserves can leave a mission exposed to foreseeable uncertainties. Workshop participants agreed that mission teams should defend margins with engineering evidence and know in advance how customer-held reserves may be released. Contracts should also keep incentives aligned through final integration, testing and delivery, not only early milestones. Contract arrangements can weaken incentives to finish a spacecraft when significant technical work remains after most fees have been earned [6].

Several workshop participants made the point that supporting infrastructure plays a critical role in maximizing mission value. For example, limited deep-space communications can constrain observing plans and consume operations staff time [7]. More capacity, commercial services where viable, and onboard prioritization deserve evaluation. But transmitting less data is not a free efficiency: raw observations may contain discoveries nobody predicted when the spacecraft was designed. Operations trades should be assessed in terms of science lost as well as dollars saved.

> **Finding.** It is important to review inherited requirements and reserves against actual mission uncertainties. Requirements and operations decisions should be evaluated by their effect on scientific return, including the value of unexpected observations.

### *Procurement*

Procurement was another topic that generated a lot of workshop discussion. Participants noted that a procurement requirement that is routine for a prime contractor may overwhelm a university laboratory or small supplier. In addition, different agency vocabularies, reporting systems, quality rules, cybersecurity provisions, and data-rights practices can force a team to repeat essentially similar administrative work. Some differences are legally or technically necessary; others may be needless barriers to competition and innovation.

There was also agreement among participants that procurements should define the performance a mission needs without prescribing every design choice. Suppliers often know practical ways to reduce costs, but they need room to propose them. Early technical dialogue, clear requirements and better coordination between contracting officers and project managers can prevent expensive changes later. Agencies should also test whether existing customization and waivers for earned-value management and other controls are being used appropriately before creating new rules.

It was noted that the form of an award matters. Universities can plan very differently for grants and procurement contracts; changing the instrument after selection may create a substantial administrative burden. Solicitations should clearly state the intended legal mechanism, and agencies should use grants only where the work and governing authority permit [8]. A faster procurement process must still preserve fair access, necessary protections, and meaningful competition.

> **Finding.** Simplifying and harmonizing project administration where requirements are genuinely equivalent; using performance-based specifications where practical; and scaling project controls to the work and risk involved can be major contributors to maximizing project effectiveness.

### *Funding Stability and Flight Cadence for Small Programs*

The workshop participants noted that in addition to the technical and procurement factors discussed above, funding stability and a sustained credible mission cadence are important both in controlling costs and helping small teams—whether company or university teams—sustain and grow their capabilities. A nominally adequate budget can still damage a mission if funding arrives unpredictably. Interrupted procurement, lost personnel, premature design commitments, and exhausted reserves can turn financial turbulence into technical risk. Small teams are especially vulnerable because they cannot readily carry specialized staff or absorb unfunded work. Jointly sponsored projects also need clear decision authority, budget responsibilities and rules that survive changes in leadership.

Predictability extends beyond individual projects. When mission competitions are sporadic, teams cannot plan for the next proposal, retain hard-won capabilities, or offer students timely flight experience. A predictably-funded cadence of opportunities lets missions overlap, enables learning across generations of hardware, and gives programs resilience when one flight fails. NASA’s Mars exploration program was discussed as an example of how successive missions can support a larger scientific strategy [9]. However, cadence is not beneficial in isolation from scientific objectives, funding, and readiness to fly. The workshop identified tradeoffs among large and small missions, continuing operations and new starts, and instrument availability and launch capacity, without establishing one preferred portfolio or schedule.

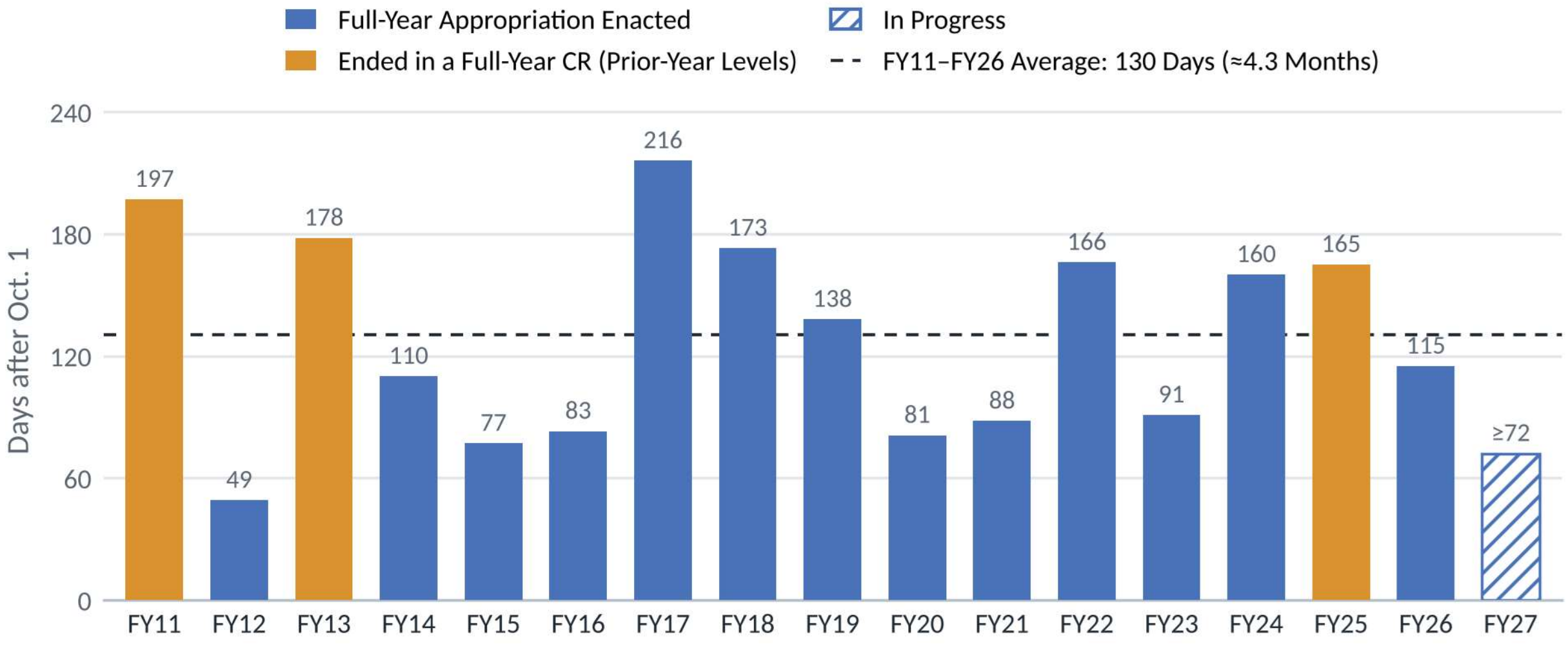

Sources: CRS Report R46595, Table 2; P.L. 112-55, 113-235, 119-74; The Planetary Society (FY2027).

*Figure 2. Days after the start of each fiscal year (October 1) until NASA’s full-year funding was enacted, FY2011–FY2027 [10–14].*

In addition, participants pointed out that solicitation dates, funded starts, launch opportunities and useful observations are distinct milestones; a published calendar without resources behind it creates false expectations. Lunar payloads for NASA’s CLPS program illustrate the danger of selecting instruments without a credible path to a compatible lander and destination [15]. Mission extensions pose another trade: a productive spacecraft should not be ended arbitrarily to free up money, but extensions must compete on continuing scientific value and full operating cost [16].

**Finding.** Reliable funding profiles and realistically financed, recurring mission opportunities strengthen workforce continuity and scientific output. It is important to protect smaller programs from avoidable disruption while retaining legitimate portfolio flexibility.

### *Collaboration Across Sectors*

Workshop participants noted that in addition to gaining potential “lessons-learned” from national security-related acquisition and oversight practices, there can be opportunities for collaboration that can benefit the civil, commercial, and national security sectors. Civil, commercial and national-security programs in a number of cases use overlapping technologies and facilities, yet they answer to different missions, authorities, and security obligations. Collaboration can make technical expertise, launch opportunities and facilities available to more users. However, it cannot erase the distinction between independent scientific research and defense objectives.

Secondary payloads are a tangible possibility for collaboration. Scientific instruments may be able to share suitable launches if orbital, integration, schedule, safety, funding and security requirements align. Better visibility into these opportunities could turn otherwise unused capacity into valuable science, but participants stressed that no given launch should be assumed to have spare room or authority to support another agency’s payload.

Dual-use instrumentation creates a different challenge. Classified requirements can restrict university involvement, while over-classification can block students from participating and limit open publication. When authorized, partners should separate protected tasks from unclassified engineering and research, with qualified personnel bridging the two. Universities will need clear policies for accepting such work. The workshop participants concluded that the aim should be practical cooperation that protects both security and scientific independence.

> **Finding.** Shared capabilities and mission-compatible rideshares can offer benefits under existing authorities. It is important to preserve open research wherever possible and keep civil science goals distinct.

### *Science Communication*

While not a central focus of the workshop, participants felt it was important to explore how best to ensure that the value of the science enabled by the mission is communicated and taken account of, both in the design and implementation of the mission, and in communicating with external stakeholders. Engineering achievements capture attention: a launch, a landing, a new propulsion system. But these are means to an end. Public investment in space science is justified by the questions missions answer, the knowledge they produce, and the capabilities they build. If the scientific case disappears behind the hardware story, it becomes harder to explain why a mission matters or which compromises are acceptable.

Scientists need to have meaningful roles in requirements formulation, instrument trades, mission operations and changes that affect observations. Scientific judgment is particularly important when a seemingly modest engineering saving would eliminate a unique measurement. Engineers and scientists should explain these choices together, in plain language, without overselling results or hiding uncertainty.

Communication should reach beyond audiences already enthusiastic about space. Different communities respond to curiosity, discovery, practical relevance, workforce opportunity and national capability. These themes can complement one another, but jobs and economic activity should not substitute for scientific merit. A compelling mission story begins with the mystery to be explored and ends with what the public will learn.

> **Finding.** It is important to keep scientific objectives visible in mission decisions and public communication. Explain engineering as the means by which important discoveries become possible.

It should be noted that important questions remained unresolved at the close of the workshop. The discussions did not settle when selective rather than full redundancy is preferable, how oversight and insight should be balanced across programs, how far planetary-protection practices should change, or how agencies should choose between mission extensions and new starts. The discussions likewise did not establish a single approach to reducing classification barriers. Nor did they determine whether redundant scientific measurements should take precedence over a greater diversity of observations. These questions depend in part on scientific goals, failure consequences, available funding, and the evidence presented for particular options and are worthy of follow-on examination and analysis.

# RECOMMENDATIONS

The recommendations listed below are proposals for consideration and were not formally adopted or prioritized by workshop participants. The recommendations are organized into three complementary levels of potential action: near-term administrative improvement, agency-level reforms, and longer-term policy changes. They draw on the report’s findings and present options arising from workshop discussion and subsequent editorial synthesis.

These proposals should be evaluated as interacting options, rather than sources of independently additive cost savings. Additional mission starts, protected small-program resources, adequate reserves, and scientifically valuable extended operations can compete for finite resources. Likewise, changes to risk tolerance, redundancy, testing, and oversight require consistent treatment of residual risk and applicable independent-assurance responsibilities. Evaluation of the recommendations should consider scientific return, life-cycle costs, schedule, implementation authority, and effects on other missions. The workshop did not assess the feasibility of implementing the recommendations as a single package.

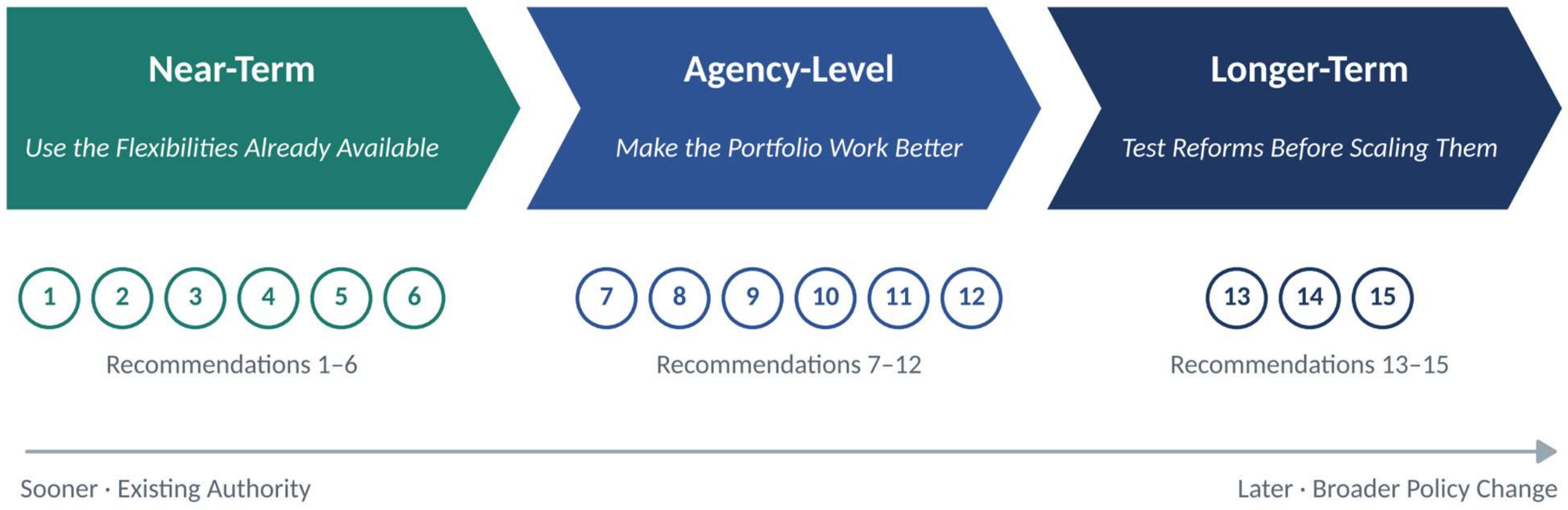

*Figure 3. Recommendations by level of action.*

## Near-term | Use the flexibilities already available

1. Establish a written, mission-specific risk posture at formulation, including who may accept technical, cost and schedule risks and how changes will be approved.

2. Require architecture reviews to compare selective and extensive redundancy using failure consequences, common-mode vulnerabilities and credible integrated test plans.

3. Streamline technical reviews: smaller qualified teams, continuity of reviewers, direct access to engineering artifacts and explicit accounting for review costs and benefits.

4. Tailor technical margins, reporting and financial controls to the project; clarify access to reserves and maintain delivery incentives through final testing.

5. Engage suppliers early to inform the solicitation. Where feasible, specify the outcomes suppliers must achieve and identify the intended grant or contract instrument before making a selection.

6. Use contract arrangements that preserve incentives through final testing and delivery; possible mechanisms include combinations of fixed and performance-linked fees tied to technical, schedule, or cost milestones defined early in the agreement.

### Agency-level | Make the portfolio work better

7. Compare acquisition and assurance practices across agencies involved in space activities; recognize equivalent qualifications where lawful while retaining mission-specific security, safety and data protections. Generate a ‘best of the best’ list of recommendations from lessons learned across agencies to enable consistency and efficiency.

8. Publish credible, funded multiyear schedules for solicitations and development starts, distinguishing them from launch and science-operations dates.

9. Protect small missions and suppliers against avoidable funding disruptions; clarify lead authority and durable commitments in joint programs.

10. Match lunar instrument selections to plausible flight opportunities, while explicitly evaluating the scientific and financial case for maintaining flight-ready payloads.

11. Evaluate deep-space communications improvements and mission extensions by full life-cycle cost and science return, including preservation of potentially valuable data.

12. Give project scientists effective participation in mission requirements, technical trades and operations; coordinate clear public explanations of the science and accepted risks.

### Longer-term | Test reforms before scaling them

13. Pilot and evaluate risk-based assurance and procurement approaches on suitable robotic missions, using evidence on reliability, schedule, cost and scientific output.

14. Expand awareness of mission-compatible civil, commercial and national-security rideshare opportunities while respecting funding, integration and security limits.

15. Examine potential sustained investment in shared capabilities, including communications infrastructure, workforce development and recurring lower-cost flight opportunities.

## CONCLUSION

“Doing more for less” is not a promise that every mission can be made cheaper. It is a commitment to make the best use of existing resources where it most improves scientific outcomes. The strongest opportunities are practical: choose risks openly, test what matters, conduct reviews that solve problems, reduce unnecessary procurement friction, and provide teams with stable resources and credible chances to fly. None of these measures removes the need for accountability. Together, they offer a better way to protect ambition when resources are tight.

The next step for the *Colorado Space Policy Center* is to turn these proposals into a focused policy agenda: identify responsible decision-makers, test existing flexibilities, and develop evidence on cost, schedule, mission risk and scientific return before advocating broad reforms.

# ACKNOWLEDGEMENTS

The workshop organizers wish to express their deep appreciation to all of the notable individuals who contributed their time and expertise to the workshop’s discussions. We also wish to thank Carter Balow and Skyler McCabe—two undergraduate students at University of Colorado Boulder who worked tirelessly to help bring the workshop to fruition. We also wish to express our thanks to Michele Callagy, who handled all of the logistical challenges of the workshop with skill and unfailing good cheer. ChatGPT from OpenAI and Claude from Anthropic were used to assist in the preparation of this report, including editorial refinement, organization, and improvements in clarity and presentation. All substantive content, analysis, findings, and recommendations were reviewed and approved by the CSPC. The authors retain full responsibility for the accuracy, integrity, and final content of this report.

# WHO WE ARE

The *Colorado Space Policy Center* (CSPC) is a versatile research and engagement center at the University of Colorado Boulder, dedicated to advancing thoughtful and prospective space policy conversations within the current political and economic climate. CSPC serves as a forum for expert dialogue, rigorous analysis of current and emerging policies, and education on these policies that shape space activities ranging from a wide variety of applications.

CU Boulder distinguishes itself by uniting all relevant academic and research units, including nationally top-ranked programs in aerospace engineering, astrophysics, geosciences, and physics, into an integrated framework that enables interdisciplinary policy research and education. By drawing from the University’s strengths in engineering, science, business, and law, CSPC ensures the engagement of students and researchers alike with space policy through a comprehensive lens, preparing our students with a better understanding of the field than peer programs can provide.